\documentclass[reprint,superscriptaddress,
preprintnumbers,
 amsmath,amssymb,
 aps,
 prd,
 twocolumn
]{revtex4-2}

\usepackage{graphicx}
\usepackage{booktabs}
\usepackage{amssymb}
\usepackage{mathtools}
\usepackage{epstopdf}
\usepackage{color}
\usepackage{bbold}
\usepackage{cancel}
\usepackage{float}
\usepackage[title]{appendix}
\usepackage{array}
\usepackage[colorlinks, citecolor=blue, linkcolor=black, urlcolor=purple]{hyperref}
\usepackage{amsfonts}
\usepackage{amsmath}
\usepackage{amsthm}
\usepackage{setspace}
\usepackage{epsfig}
\usepackage[table,xcdraw,usenames,dvipsnames]{xcolor}
\usepackage{tabularx}
\usepackage{empheq}
\usepackage{mathrsfs}
\usepackage{xcolor}
\usepackage{ulem}
\usepackage{slashed}
\usepackage{multirow}
\usepackage{braket}
\usepackage{dsfont}
\usepackage{upgreek}
\usepackage{bigints}
\usepackage{ stmaryrd }
\usepackage{comment}
\usepackage{bm}
\usepackage{tikz}

\definecolor{colorPSgold}{rgb}{0.996,0.745,0.063}
\definecolor{colorPSblue}{rgb}{0.000,0.322,0.624}

\usepackage{units}

\begin{document}

\preprint{CERN-TH-2026-345}

\title{The Three Fates of the Proton in Minimal Unified Theories}

\author{Seth Koren}
\affiliation{Theoretical Physics Department, CERN, 1211 Geneva, Switzerland}
\affiliation{Department of Physics and Astronomy, University of Notre Dame, South Bend, IN 46556, USA}

\author{Adam Martin}
\affiliation{Department of Physics and Astronomy, University of Notre Dame, South Bend, IN 46556, USA}

\author{Pablo Sesma}
\affiliation{Institut de Física d’Altes Energies (IFAE) and The Barcelona Institute of Science and Technology (BIST), Campus UAB, 08193 Bellaterra, Barcelona, Spain}%

\date{\today}

\begin{abstract}
We complete the classification of gauge-mediated proton decay in minimal unified theories by calculating the rate in electroweak-flavor unification. With solely the Standard Model fermions and three right-handed neutrinos, there are five such theories. The classic three unify one generation at a time. In $SU(5)$ and $\mathrm{Spin}(10)$, gauge boson exchange mediates proton decay, while in Pati-Salam the three generations protect the proton by the same discrete global symmetry as in the Standard Model. Unifying these very generations can either secure proton stability by gauge symmetry in color-flavor unification or precipitate its decay by tunneling in electroweak-flavor unification. Here the ordinary weak instanton responsible for $\Delta B=3$ is made out of three unified instantons, each inducing $\Delta B=1$. Both gauge boson exchange and instantons generate dimension-six operators, yet present searches probe scales twelve orders of magnitude apart, $10^{15}$ GeV in $SU(5)$ and a few TeV in our benchmark. Could we tell the difference? Gauge boson exchange necessarily induces mixed-chirality operators, whereas instantons can violate this selection rule and here generate purely chiral ones. Consequently, we expect roughly one $\eta e^+$ decay per two $\pi^0e^+$ decays for instantons, compared with one per thousand for gauge boson exchange.
\end{abstract}

\maketitle


\begin{table*}[!t]
    \centering
    \begin{minipage}[c]{0.46\textwidth}
    \renewcommand{\arraystretch}{1.2}
        \centering
        \begin{tabular}{|c|c|c|}\hline
             & Perturbative & Nonperturbative \\ \hline
            $SU(5)$ & Yes & Not for $N_g > 1$ \\ \hline
            $\mathrm{Spin}(10)$ & Yes & Not for $N_g > 1$ \\ \hline
            Pati-Salam & No, accidental $U(1)_X$ & Not for $N_g>1$ \\ \hline
            Electroweak-flavor & No, accidental $U(1)_X$ & Yes \\ \hline
            Color-flavor & \multicolumn{2}{c|}{No, gauge symmetry} \\ \hline
        \end{tabular}
        \caption{Gauge-mediated proton decay in minimal unified theories. $N_g$ denotes the number of fermion generations.}
        \label{tab:decayComparison}
    \end{minipage}%
    \hfill
    \begin{minipage}[c]{0.50\textwidth}
        \centering
        \setlength{\tabcolsep}{4pt}
        \begin{tabular}{|c|c|c|c|c|c|}\hline
            \multicolumn{2}{|c|}{Field} & $SU(4)$ & $Sp(6)_L$ & $Sp(6)_R$ & Copies \\ \hline
            \multirow{2}{*}[-1.6pt]{\shortstack{Weyl\\fermions}}
            & $\Psi_L$    & $\mathbf{4}$       & $\mathbf{6}$  & $\mathbf{1}$  & 1 \\
            & $\Psi_R$    & $\mathbf{4}$       & $\mathbf{1}$  & $\mathbf{6}$  & 1 \\ \hline
            \multirow{2}{*}[-1.6pt]{\shortstack{Real\\scalars}}
            & $\Phi_L^a$  & $\mathbf{1}$       & $\mathbf{14}$ & $\mathbf{1}$  & 3 \\
            & $\Phi_R^a$  & $\mathbf{1}$       & $\mathbf{1}$  & $\mathbf{14}$ & 3 \\ \hline
            \multirow{3}{*}[-2.8pt]{\shortstack{Complex\\scalars}}
            & $H_r$       & $\mathbf{1}$       & $\mathbf{6}$  & $\mathbf{6}$  & 2 \\
            & $\chi$      & $\mathbf{\bar{4}}$ & $\mathbf{1}$  & $\mathbf{6}$  & 1 \\
            & $D$         & $\mathbf{6}$       & $\mathbf{1}$  & $\mathbf{1}$  & 1 \\ \hline
        \end{tabular}
        \caption{Field content of our EWFU benchmark.}
        \label{tab:fields}
    \end{minipage}
\end{table*}

\section{Introduction}
\label{sec:Introduction}

What would we learn about unification from the discovery of proton decay? And in the meantime, what unification scales are we probing by looking for it? For theories which unify one generation of fermions at a time we have understood the broad answers to these questions for some fifty years~\cite{Pati:1974yy,Georgi:1974sy,Georgi:1974my,Fritzsch:1974nn,Gell-Mann:1976xin,Langacker:1980js}. However, it is a fundamental and rather consequential fact of Nature that we have three generations. Indeed, with only one, the proton would decay even in the Standard Model~\cite{Koren:2022bam,Wang:2022eag}. What then becomes of proton stability when we unify the generations themselves?

We can now address this question systematically. Ref.~\cite{Allanach:2021bfe} recently classified the possible semisimple unifications of the SM fermions plus three right-handed neutrinos, and no more fermions at all. The classic `vertical' theories repeat the same unification three times to account for the generations. In $SU(5)$ and $\mathrm{Spin}(10)$ the heavy gauge bosons themselves mediate proton decay, while in Pati-Salam the proton retains the protection it enjoys in the SM. But we can also unify the generations themselves. Remarkably, there are two ways of doing so which combine the three copies of each Pati-Salam multiplet into a single irreducible representation by twisting gauged flavor into either the color or electroweak part of the gauge group. We refer to these five possibilities as `minimal unified theories'.

In  $SU(12) \times SU(2)_L \times SU(2)_R$ color-flavor unification, proton stability enjoys the protection of a gauge symmetry, a discrete subgroup of which can remain unbroken and  forbid decay absolutely \cite{Babu:2003qh,Davighi:2022qgb,Delgado:2026lwj}. This leaves $SU(4)_C \times Sp(6)_L \times Sp(6)_R$ electroweak-flavor unification (EWFU)~\footnote{There also exists an interesting left-right asymmetric version of electroweak flavor unification which replaces $Sp(6)_R$ with $SO(6)_R$. Our conclusions will apply equally to this theory.}. Here too one might expect the proton to remain stable, as the gauge interactions preserve the very same accidental symmetry which forbids perturbative proton decay in Pati-Salam~\cite{Davighi:2022fer,Davighi:2022vpl}.

In this Letter we show that this expectation is mistaken, and in EWFU the proton decays by instantons of the unified gauge group. In calculating its lifetime we complete the classification of gauge-mediated proton decay in minimal unified theories. We thus find three qualitatively different fates for the proton. It may decay perturbatively, it may be perturbatively stable and yet decay by tunneling, or it may remain absolutely stable~\footnote{These three possibilities exhaust the catalogue of Ref.~\cite{Allanach:2021bfe}, including theories which unify different generations differently (e.g. \cite{Davighi:2022bqf}), unify only some generations together, or have separate horizontal gauge factors. Interestingly, proton decay in such theories can require combining instantons of several gauge groups. E.g.\ in $SU(4)\times SU(2)_L\times SO(6)_R$, which unifies all the right-handed generations but not the left, we must combine an $SU(2)_L$ instanton giving $\Delta B=3$ with an $SO(6)_R$ instanton giving $\Delta B=-2$. Furthermore if we instead supplement normal Pati-Salam with a horizontal $SO(3)_R$ unifying the right-handed generations, proton decay requires four instantons $3+3+3-8=1$!}.

There are two impediments to the decay of a proton by an ordinary $SU(2)_L$ instanton of the Standard Model. The first is that with three generations the instanton violates baryon number by three units, so that the proton is exactly stable. The second is that the rate of baryon number violation is ridiculously suppressed by the small weak gauge coupling entering the instanton action. Unifying the three generations in EWFU removes both obstacles together.
The embedding of $SU(2)_L$ in $Sp(6)_L$ has index three, as characterized by the homotopy group $\pi_3(Sp(6)_L/SU(2)_L) = \mathbb{Z}_3$, meaning that the normal $SU(2)_L$ instanton is a charge-three instanton of $Sp(6)_L$~\cite{Csaki:1998vv}.
A unit instanton has only a third as many fermion zero modes, giving precisely the $\Delta B=1$ required for proton decay. And the same embedding index also enters the matching of gauge couplings, giving $g_L^2=3g_2^2$ at tree level and thus dividing the instanton action by three, drastically increasing the rate \footnote{Interestingly, the index-three embedding of color in color-flavor unification also has important phenomenological consequences for its instanton effects. There the ultraviolet instanton effects can be understood from the infrared as explicit breaking of a non-invertible chiral symmetry \cite{Cordova:2024ypu,Delgado:2024pcv,Choi:2026oqz,Delgado:2026lwj}.}. 
So how high a scale of unification are we probing with the mind-boggling experimental limit $\tau/\mathrm{Br}(p\rightarrow e^+\pi^0)>2.4\times10^{34}$~yr~\cite{Super-Kamiokande:2020wjk}?

To calculate the proton lifetime in this theory we must perform what to our knowledge is the first explicit semiclassical calculation of an instanton amplitude in a nonsupersymmetric $Sp(2N)$ gauge theory with $N>1$. We must also understand the effects of spontaneous symmetry breaking by scalars past fundamentals and adjoints; here in the traceless antisymmetric $\mathbf{14}$ of $Sp(6)$. Interestingly the distinction between the symmetric and antisymmetric tensors of $Sp(6)$ will turn out to have important implications for the flavor structure of proton decay.

In the companion article \cite{PRDpaper} we review gauge-mediated decay and discuss scalar-mediated decay in these five theories, develop a general formalism for constrained instanton calculations in any theory, and apply it pedagogically to the multiscale EWFU theory of Ref.~\cite{Davighi:2022fer}.

\section{Electroweak Flavor Unification} \label{sec:EWFU}
The idea of unifying weak interactions and flavor in $Sp(6)$ goes back at least to \cite{Kuo:1984gz,Kuo:1984md,Bagneid:1987tc}, and the EWFU gauge theory has appeared in intersecting brane constructions \cite{Cvetic:2004nk,Cvetic:2004xx}. In EWFU all of the SM fermions plus three right-handed neutrinos are unified into the left-handed Weyl fermion $\Psi_L \sim (\mathbf 4,\mathbf 6,\mathbf 1)$ and the right-handed $\Psi_R \sim (\mathbf 4, \mathbf 1, \mathbf 6)$. 
Ref.~\cite{Davighi:2022fer} proposed an EWFU model of quark flavor in which the parametric structure of the Yukawas arises from the hierarchy of intermediate scales while breaking down to the Standard Model. $Sp(6)_L$ first breaks to the flavor-deconstructed $SU(2)^3$ before reunifying into the universal $SU(2)_L$. See Refs.~\cite{Davighi:2023xqn,Gosnay:2026dye}
for further phenomenology of this breaking pattern.

Here, to isolate the constraint from proton stability on the scale of EWFU itself, we instead exhibit a theory in which realistic quark masses and mixings can be obtained with a single breaking scale $G_{\rm EWFU} \rightarrow G_{\rm SM}$ at $\Lambda_{\rm EWFU} \equiv M$. While flavor constraints will turn out to be stronger in this benchmark, we expect the one-scale breaking to give a rather conservative lower bound from proton decay. Indeed separating the flavor-deconstruction and reunification scales can alleviate flavor constraints while giving proton decay already at the lower scale by generation-dependent weak instantons \cite{Morrissey:2005uza,Fuentes-Martin:2014fxa} with the enhanced weak gauge coupling.

The instanton calculation itself depends on relatively few details of our model. The matter content of Table II enters the one-loop fluctuation factor through just two counts, the beta function coefficient $b_G$ and a graded sum $\alpha_G$ of 't Hooft's $\alpha(t)$~\cite{tHooft:1976snw} over multiplets of the minimally embedded instanton $SU(2)$~\cite{Bashilov:1978pav}. Including the gauge contributions we find
\begin{gather}
     (b_4,b_L,b_R)=\left(28,31,29\right)/3, \\ (\alpha_L, \alpha_R) = \alpha(1)(1,1) + \alpha(1/2) (18,22).
\end{gather}
With all $b_G$ positive the gauge factors are asymptotically free and our calculation will be insensitive to instantons much smaller than $1/M$, which is another reason for studying this model here over the model of Ref.~\cite{Davighi:2022fer}.

As $Sp(6)$ is broken, the other details that matter for the constrained instanton computation are the vevs of the scalars doing this Higgsing: $\Phi_L^a, \Phi_R^a$, and $\chi$, which we take to have a common scale $M$. 
To orient the vevs, note our convention is to order the fundamental by family, e.g. $\Psi_L^4 = (\nu_1, e_1, \nu_2, e_2, \nu_3, e_3)^T$, which means the symplectic form is $J_s = \mathbf{1}_3 \otimes i\sigma_2$. Using this to raise one $Sp(6)$ index of $\Phi_s^a$, following \cite{Cvetic:2004nk} we take for both $s=L,R$,
\begin{align}
 \langle \Phi_s^a \rangle &= M S_a \otimes \mathbf{1}_2,\qquad
 S_1={\rm diag}(-1,0,1),\nonumber\\
 S_2&=E_{12}+E_{21},\qquad S_3=E_{23}+E_{32},
 \label{eq:letter_vevs}
\end{align}
where $E_{ij}$ has a single unit entry in row $i$, column $j$. The first vev distinguishes the three $SU(2)$ subgroups and the other two link them together into the diagonal. A vev $M$ for $\chi$ in the leptonic direction of the $\mathbf{\bar{4}}$, with third family index and $T_R^3=-1/2$, completes the breaking, leaving $Y=T_R^3+Q_{B-L}/2$.

The gauge interactions enjoy an accidental global matter number symmetry $U(1)_{Q+L}\equiv U(1)_X$ counting quarks and leptons alike, which combines with $SU(4)_C$ into $U(4)\cong[SU(4)_C\times U(1)_X]/\mathbb Z_4$. We preserve this symmetry in our Lagrangian, and the $\chi$ vev leaves unbroken baryon number $B=(X+Q_{B-L})/4$, ensuring perturbative proton stability. However, ABJ anomalies with $Sp(6)_{L,R}$ break $U(1)_X$ down to precisely the gauged $\mathbb Z_4$, allowing $\Delta B=\Delta L=1$ as we will see explicitly below.

Having collapsed all of the intermediate scales, we can instead get hierarchical quark Yukawas by judicious choice of scalar potential to give the light Higgs an appropriate flavor profile. The important interactions include 
\begin{align}
\mathcal L &\supset y_r\Psi_L H_r\Psi_R^c - \kappa_r^{ab} H_r^\dagger \Phi_L^a \Phi_R^b H_r.
\label{eq:benchmark_lagrangian}
\end{align}
Gauge and Lorentz contractions are implicit, hermitian conjugates are understood, and the multiplicity labels $r=1,2$ and $a,b=1,2,3$ are summed. The theory contains weak doublets $H^{u,d}_{r,ij}$ coupling to up or down quarks of families $i,j$ for a 36HDM in total. We tune the potential to leave one light Higgs aligned mostly with the third generation. 
The mixed quartic can, for example, mix $H^u_{1,33}$ with $H^u_{1,22}$ and in turn with $H^u_{1,11}$, giving a charm Yukawa through one small mixing and an up Yukawa through two.

By mixing $H_1$ with $H_2$ and coupling them to $\chi$ we can give the same light Higgs a quite different down profile, accommodating the observed CKM matrix. 
The appendix constructs this quark fit and shows how the sextet $D$ can split down-quark and charged-lepton Yukawas without the large $(\mathbf{15},\mathbf6,\mathbf6)$ Higgs that would spoil asymptotic freedom.

Since we break in one step, we may directly run the SM gauge couplings up and match them at the scale $M$. At tree level,
\begin{equation}
    g_4^2=g_3^2,\qquad g_L^2=3g_2^2,\qquad g_R^2=\frac{3g_Y^2g_3^2}{g_3^2-\frac23g_Y^2},
\end{equation}
where $g_Y$ has the standard SM normalization. The details of the potential come in at one-loop, where the $\overline{\text{MS}}$ correction to the weak matching has~\cite{Weinberg:1980wa,Hall:1980kf}
\begin{equation}
    3 g_L^{-2} = g_2^{-2} + \frac{1}{48\pi^2} \big[10(1 - 21 \ell_V) + 8 \ell_T + 35 \ell_H\big].
    \label{eq:one-loop-matching-gauge-coupling}
\end{equation}
Here $\ell_i = \ln(\bar m_i/M)$, with $\bar m_{V,T,H}$ the geometric mean masses of the five massive vector triplets, four physical real scalar triplets, and 35 complex scalar doublets, respectively. 
The vevs in Eq.~\eqref{eq:letter_vevs} fix $\bar m_V = 3^{1/5} 2^{-1/2} g_L M$ while $\bar m_T$ and $\bar m_H$ bring additional dependence on the potential. 

For the breaking scales of interest, $g_L>g_R$, so that the instantons of $Sp(6)_L$ are exponentially stronger than their right-handed counterparts. For example at $M=10$ TeV in $\overline{\text{MS}}$ we have $g_L \simeq 1.09$ and $g_R \simeq 0.67$ \cite{Antusch:2025fpm}, giving a relative suppression of more than forty orders of magnitude.

\section{Proton Decay in Electroweak Flavor Unification} \label{sec:protonDecay}

We now calculate the leading contribution to proton decay from unit $Sp(6)_L$ instantons. We extend 't Hooft's instanton calculation~\cite{tHooft:1976rip,tHooft:1976snw} and Affleck's constrained instanton treatment of spontaneous symmetry breaking~\cite{Affleck:1980mp} to $Sp(6)$ broken by scalar vevs in the $\mathbf{14}$. An integrated pedagogical walkthrough of this calculation, including the generalizations to other gauge groups, representations and symmetry-breaking patterns, will be given in Ref.~\cite{PRDpaper}.

\subsection{Instanton-induced proton decay}

In our family basis an $SU(2)_L$ instanton $A$ sits in $Sp(6)_L$ as $\mathrm{diag}(A,A,A)$ and so has charge three. For charge one we can simply embed the minimal BPST instanton as $\mathrm{diag}(A,0,0)$~\cite{Belavin:1975fg,Bernard:1977nr} under which $\mathbf6\downarrow_{SU(2)_{\rm inst}}=\mathbf{2}\oplus4\cdot \mathbf{1}$. Only the first family transforms under this $SU(2)_{\rm inst}$, so there is just one fermion zero mode per $SU(4)_C$ component of $\Psi_L$. Integrating over the four Grassmann coordinates antisymmetrizes the $SU(4)_C$ indices, and the resulting $\epsilon_{ABCD}$ picks out one quark of each color and one lepton, giving $Q_1Q_1Q_1L_1$.

Of course our choice of the first family was arbitrary. To see which combinations of families enter proton decay we calculate the direct gauge contribution to the coefficients of the dimension-six operators~\cite{Weinberg:1979sa,Wilczek:1979hc,Abbott:1980zj}
\begin{equation}
\begin{aligned}
    \Delta\mathcal L_{\Delta B=1}^{L}
       &=\sum_{f,g,h,k=1}^3 C_{L;fghk}\mathcal O_{fghk}
          +\mathrm{h.c.}\,,\\
    \mathcal O_{fghk}
       &=\frac12\epsilon_{abc}\epsilon_{rs}\epsilon_{tu}
          (Q_f^{ar}Q_g^{bs})(Q_h^{ct}L_k^u)\,.
\end{aligned}
\label{eq:results-operator}
\end{equation}
Here $Q_f=(u_f,d_f)^T$ and $L_f=(\nu_f,e_f)^T$ are the doublets of family $f$, $a,b,c$ label colors, $r,s,t,u$ are weak indices, and parentheses denote Weyl spinor contractions.

Weighting all instanton orientations equally would contract the $Sp(6)_L$ indices pairwise with $\mathbb J_L=\mathbf1_3\otimes i\sigma_2$, giving $\sum_{f,h}\mathcal O_{ffhh}$ with a common coefficient. But in the presence of the vevs some orientations cost more scalar action than others. Does this simply split the coefficients of the $\mathcal O_{ffhh}$, or can we also generate, say, $\mathcal O_{1212}$? To compute $C_{L;fghk}$, we must integrate over all inequivalent orientations obtained by rotating $\mathrm{diag}(A,0,0)$ by $\Omega\in Sp(6)_L$, weighted by the additional action $\exp(-S_{\rm lift})$ induced by the symmetry-breaking vevs. Writing $W$ for the first two columns of $\Omega$ gives
\begin{equation}
    A_{\mu}^{\rm I}=W A_{\mu}^{\rm BPST}W^{\dagger}\,,\quad P=WW^{\dagger}\,,\quad W^{\dagger}W=\mathbf{1}_2\, .
\end{equation}

Here $P$ projects onto the plane spanned by the one instanton doublet in the $\mathbf{6}$. The symplectic condition fixes the second column of each $2\times 2$ family block in terms of the first, giving $W_f=\sqrt{T_{ff}}\,U_f$ with $U_f\in SU(2)$ and $\sum_f T_{ff}=1$. Here $T_{ff}$ denotes the fraction of the instanton doublet in family $f$, while $U_f$ specifies its weak orientation. Thus for each color the instanton acts on
\begin{equation}
    Q_{\rm inst}=\sum_{f=1}^3\sqrt{T_{ff}}U_f^\dagger Q_f\,,
\end{equation}
and likewise on the lepton doublets with the same $W_f$. The two independent family fractions and the three $SU(2)$ rotations account for the eleven orientation coordinates of $Sp(6)/[Sp(4)\times\mathbb Z_2]$~\cite{Benvenuti:2010pq}.

A common right rotation $W_f\to W_f R$, with $R\in SU(2)_{\rm inst}$, rotates the instanton within its plane and leaves the projector $P$ unchanged. The plane itself is therefore specified by the two independent family fractions and two relative rotations, which we may take to be $U_2U_1^\dagger$ and $U_3U_1^\dagger$. A common weak rotation $W_f\to VW_f$, with $V\in SU(2)_L$, conjugates both relative rotations by $V$. This generally moves the instanton plane, but preserves the symmetry-breaking vevs.

Together, $R$ and $V$ act on the four real components of each $W_f$ by a common $SO(4)\cong [SU(2)_L\times SU(2)_{\rm inst}]/\mathbb Z_2$ rotation. The five remaining orientation variables can be expressed in terms of the family overlaps
\begin{equation}
    T_{fg}=\frac12\operatorname{tr}_2(W_f^\dagger W_g)=\frac{1}{2}\sqrt{T_{ff}T_{gg}}\operatorname{tr}_2(U_f^\dagger U_g)\,.
\end{equation}
These are the scalar products of the three family four-vectors. While $T_{ff}$ gives the fraction of the instanton doublet in family $f$, $2T_{12}$, for instance, gives the difference between the fractions along $(Q_1+Q_2)/\sqrt2$ and $(Q_1-Q_2)/\sqrt2$.

We first give the measure before including the vevs. For a unit instanton in a compact simple gauge group $G$, we work in the Pauli-Villars scheme and separate the finite fluctuation factor $e^{-\alpha_G}$ from the reduced density $\updelta_G$, following the convention used for $SU(N)$ in Ref.~\cite{Sesma:2024tcd}. Combining the bosonic collective-coordinate measure~\cite{Ito:1996hy,Shifman:1999mv} with the one-loop fluctuation determinants~\cite{tHooft:1976snw,Bashilov:1978pav,Bernard:1979qt,Cordes:1985um,Csaki:2019vte} gives
\begin{equation}
\begin{aligned}
    d\mu_{\rm I}^G&=e^{-i\theta_G-\alpha_G}\,d^4x_0\,\frac{d\rho}{\rho^5}\,\updelta_G(\rho;\mu)\,d\widetilde\mu_G(\Omega)\,,\\
    \updelta_G(\rho;\mu)&=c_G\,S_G^{2C_2(G)}e^{-S_G}(\mu\rho)^{b_G}\,.
\end{aligned}
\label{eq:results-reduced-density}
\end{equation}
Here $S_G=8\pi^2/g_G^2(\mu)$ is the instanton gauge action, $b_G$ is the one-loop beta-function coefficient, and $C_2(G)$ is the quadratic Casimir of the adjoint. We normalize the orientation measure to one, $\int d\widetilde\mu_G(\Omega)=1$, and include the orientation volume in $c_G$ together with the normalization of the bosonic zero-mode Jacobian. For $Sp(6)$, with $T(\mathbf6)=1/2$, we have $C_2(G)=4$ and $c_G=1/(4\pi^2\,5!)$ in our conventions~\cite{PRDpaper}.

In the presence of a scalar vev, the components charged under this embedded $SU(2)_{\rm inst}$ develop a spatial profile across the instanton core. Their kinetic energy raises the Euclidean action by an amount that depends on the instanton size $\rho$ and its orientation relative to the vev. In the constrained-instanton construction one determines this action at fixed $\rho$ and then integrates over $\rho$~\cite{Affleck:1980mp}. At leading order in the constrained-instanton expansion, the scalar profile solves $D^2\Phi=0$ in the instanton background, with $\Phi(x)\to\langle\Phi\rangle$ at infinity. For a scalar in a representation $\boldsymbol{R}$, let $\Pi_j^{(\boldsymbol{R})}(\Omega)$ project onto the components of isospin $j$ under the embedded $SU(2)_{\rm inst}$. In singular gauge the solution is~\cite{tHooft:1976snw}
\begin{equation}
    \Phi_j(r)=\left(\frac{r^2}{r^2+\rho^2}\right)^j\langle\Phi_j\rangle\,,
\end{equation}
with $r=|x-x_0|$ and $\Phi_j=\Pi_j^{(\boldsymbol{R})}(\Omega)\Phi$. On this solution the kinetic action reduces to a surface term at infinity, giving~\cite{PRDpaper}
\begin{equation}
    S_{\rm lift}^{(\Phi)}(\rho,\Omega)=4\pi^2\rho^2\sum_j j\,\left\|\Pi_j^{(\boldsymbol{R})}(\Omega)\langle\Phi\rangle\right\|_{\rm kin}^2\,,
\end{equation}
where the norm is fixed by the scalar kinetic term. At this order in the constrained-instanton expansion, the instanton measure in Eq.~\eqref{eq:results-reduced-density} is thus modified as $d\mu_{\rm I}^G\to d\mu_{\rm I}^G\,e^{-S_{\rm lift}(\rho,\Omega)}$. 

At the EWFU scale, the left-handed sector is broken by three real fields $\Phi_L^a$ in the $\mathbf{14}$. Under the minimal instanton embedding, $\mathbf{14}\downarrow_{SU(2)_{\rm inst}}=4\cdot\mathbf2\oplus6\cdot\mathbf1$. Since the $\mathbf{14}$ is an antisymmetric two-index tensor, its doublet components have one index in the fundamental doublet subspace and one in its complement. Recall that $P=WW^{\dagger}$ projects onto this doublet in the fundamental $\mathbf{6}$. In the matrix representation of $\langle\Phi_L^a\rangle= MS_a\otimes \mathbf{1}_2$, the doublet components are therefore selected by the off-diagonal blocks obtained from the projector
\begin{equation}
    \Pi_{1/2}^{(\mathbf{14})}(\Omega)\langle\Phi_L^a\rangle=P\langle\Phi_L^a\rangle(\mathbf1_6-P)+(\mathbf1_6-P)\langle\Phi_L^a\rangle P\,.
    \label{eq:projector-14-on-doublet}
\end{equation}
Using $j=1/2$ and the real-field normalization we obtain
\begin{equation}
    S_{\rm lift}(\rho,P)=\pi^2\rho^2\sum_{a=1}^3\operatorname{Tr}\left[P\langle\Phi_L^a\rangle(\mathbf1_6-P)\langle\Phi_L^a\rangle P\right].
    \label{eq:results-lifting}
\end{equation}
Each trace is the squared norm of the corresponding off-diagonal block.

For the benchmark vevs of Eq.~\eqref{eq:letter_vevs}, we can express this action directly in terms of the family overlaps. The symplectic pairing of the columns of $W$ gives $W_f^\dagger W_g+W_g^\dagger W_f=2T_{fg}\mathbf1_2$, so $W^\dagger(S\otimes\mathbf1_2)W=\operatorname{tr}(ST)\mathbf1_2$ for any real symmetric family matrix $S$. Applying this identity to $S_a^2$ and $S_a$ in Eq.~\eqref{eq:results-lifting} gives $S_{\rm lift}(\rho,T)=2\pi^2\rho^2 M^2F(T)$, with
\begin{equation}
\begin{aligned}
    F(T)&=\sum_{a=1}^3\left\{\operatorname{tr}(S_a^2T)-[\operatorname{tr}(S_aT)]^2\right\}\\
        &=2-(T_{11}-T_{33})^2-4T_{12}^2-4T_{23}^2\,,
\end{aligned}
\label{eq:results-benchmark-lifting}
\end{equation}
where we used $\sum_a S_a^2=2\mathbf1_3$. Since the three $S_a$ have no common eigenvector, $F(T)>0$ for every orientation. Thus large instantons are suppressed in every orientation. Notice also that at fixed family fractions the vevs favor large $|T_{12}|$ and $|T_{23}|$. Whether this generates $\mathcal O_{1212}$ depends on how the fermion vertex varies with these same overlaps.

It remains to project the four external fermions onto this same instanton doublet.
At large distance, each zero mode approaches a free Weyl propagator times its residue. For an external fermion of family $f$ and weak index $r$, amputation thus gives $2\pi\rho\,(W_f^\dagger)_{\alpha r}=2\pi\rho\,(W_f)^*_{r\alpha}$, where $\alpha$ is the Weyl index.

At fixed $T$, the common $SO(4)$ rotation leaves the scalar weight in Eq.~\eqref{eq:results-benchmark-lifting} unchanged but acts on all four fermion residues through $(W_f)^*_{r\alpha}$. Factoring out $(2\pi\rho)^4$, we average the product of the four $W_f^*$ factors over this rotation. Matching onto $\mathcal O_{fghk}$ in Eq.~\eqref{eq:results-operator} gives the family tensor
\begin{equation}
    \mathcal K_{fg;hk}(T)=\frac{5T_{fg}T_{hk}-T_{fh}T_{gk}-T_{fk}T_{gh}}{18}\,.
    \label{eq:results-family-kernel}
\end{equation}
We denote the remaining average over the five independent family overlaps by $\langle\cdots\rangle_T$, with normalized measure $d\widetilde\mu_T=(240/\pi^2)\delta(1-\operatorname{tr}T)\prod_{f\leq g}dT_{fg}$ over positive semidefinite matrices $T$. As a check, weighting all orientations equally gives $\langle\mathcal K_{fg;hk}\rangle_T=\delta_{fg}\delta_{hk}/42$. Thus we recover the $Sp(6)_L$ contraction $\sum_{f,h}{\cal O}_{ffhh}$, pairing families just as in $\mathbb J_L=\mathbf1_3\otimes i\sigma_2$. The measure and the family tensor will be derived in Ref.~\cite{PRDpaper}.

What, then, must the vevs do to generate $\mathcal O_{1212}$? Comparing two entries of Eq.~\eqref{eq:results-family-kernel}, we have
\begin{equation}
    \mathcal K_{11;11}=\frac{T_{11}^2}{6}\,,\qquad\mathcal K_{12;12}=\frac{4T_{12}^2-T_{11}T_{22}}{18}\,.
\end{equation}
The first is positive whenever the first family participates. The second averages to zero for uniform relative weak rotations, even at fixed family fractions. To see this, recall that $T_{12}$ is the scalar product of two four-vectors. Taking the first axis along $W_2$, $T_{12}^2$ is $T_{22}$ times the square of the first component of $W_1$. By symmetry each of the four components contributes equally to $T_{11}$ on average, so $\langle T_{12}^2\rangle_{\rm rel}=T_{11}T_{22}/4$. Thus no weighting of the family fractions alone can generate $\mathcal O_{1212}$.

But notice in Eq.~\eqref{eq:results-benchmark-lifting} that precisely the same $4T_{12}^2$ which increases $\mathcal K_{12;12}$ lowers the action. Indeed, holding $\rho$, the family fractions and $U_2,U_3$ fixed, the weight for $U_1$ is proportional to $\exp(8\pi^2\rho^2M^2T_{12}^2)$. The positive contributions to the average of $\mathcal K_{12;12}$ now receive greater weight than the negative ones, so the average is positive at every size whenever both families participate. Thus we do generate $\mathcal O_{1212}$.

To determine the size of the effect we must restore the normalization and integrate over $\rho$.
The fermion zero-mode measure supplies a further factor $\rho^2$. Together with the four amputated residues, this converts $d\rho/\rho^5$ in Eq.~\eqref{eq:results-reduced-density} into $(2\pi)^4\,d\rho\,\rho$. The integral over the instanton position gives the spacetime integral of the local interaction. Including the scalar weight, we obtain the matching coefficient at $\mu=M$,
\begin{multline}
 C_{L;fghk}(M)=(2\pi)^4 e^{-i\theta_L-\alpha_L}
 \int_0^\infty d\rho\,\rho\,\updelta_{Sp(6)}(\rho;M)\\
 {}\times\left\langle
 \mathcal K_{fg;hk}(T)\,e^{-2\pi^2\rho^2M^2F(T)}
 \right\rangle_T\,.
 \label{eq:results-coefficient-before-size}
\end{multline}
The size integral behaves as $d\rho\,\rho(M\rho)^{b_L}$ at small $\rho$ and is ultraviolet convergent for $b_L>-2$. Since $F(T)>0$ for every orientation, we can perform the size integral at fixed $T$ using the leading constrained instanton action. With $(2\pi)^4c_{Sp(6)}=\pi^2/30$, this gives  
\begin{equation}
\begin{aligned}
    C_{L;fghk}(M)
       &=\frac{\mathcal I_{fg;hk}(b_L)}{M^2}\,e^{-i\theta_L-\alpha_L+\frac{2}{3}}S_M^8e^{-S_M}\,,\\
    \mathcal I_{fg;hk}(b_L)&=\frac{\pi^2\Gamma(\nu)}{60(2\pi^2)^\nu}\left\langle\frac{\mathcal K_{fg;hk}(T)}{F(T)^\nu}\right\rangle_T\,,
\end{aligned}
\label{eq:results-direct-coefficient}
\end{equation}
where $\nu=1+b_L/2$ and $S_M=8\pi^2/g_L^2(M)$, with $g_L(M)$ the $\overline{\rm MS}$ gauge coupling obtained from the one-loop matching to $g_2(M)$ given in Eq.~\eqref{eq:one-loop-matching-gauge-coupling}. Converting the density from Pauli-Villars to $\overline{\rm MS}$ gives the factor $e^{C_2(G)/6}=e^{2/3}$ at this order \cite{Nason:1993ak}.

For the two examples above, taking $b_L=31/3$ gives
\begin{equation}
    \mathcal I_{11;11}=4.13\times10^{-10}\,,\qquad\mathcal I_{12;12}=6.51\times10^{-11}\,.
\end{equation}
There remains a simple selection rule. For our benchmark vevs, both $F(T)$ and the orientation measure are invariant under $T_{fg}\to\eta_f\eta_g T_{fg}$, with $\eta_f=\pm1$, while $\mathcal K_{fg;hk}$ acquires a factor $\eta_f\eta_g\eta_h\eta_k$. Thus each family label must still occur an even number of times, though a family appearing twice can now occur once in each bilinear.

Where did it matter that we broke $Sp(6)_L$ with the $\mathbf{14}$? Suppose we broke to the very same diagonal $SU(2)_L$ with adjoint vevs, written as Hermitian matrices $\mathcal H_a$. Under the minimal instanton embedding, $\mathbf{21}\downarrow_{SU(2)_{\rm inst}}=\mathbf{3}\oplus 4\cdot \mathbf{2}\oplus 10 \cdot \mathbf{1}$. The doublet projector has the same form as in Eq.~\eqref{eq:projector-14-on-doublet}. The block with both indices in the instanton doublet was a singlet for the antisymmetric $\mathbf{14}$. For the symmetric $\mathbf{21}$ it is a triplet, $\Pi_1^{(\mathbf{21})}(\Omega)\mathcal H_a=P\mathcal H_a P$. With weight $j=1$ this triplet adds back precisely the term quadratic in $P$ that was subtracted in Eq.~\eqref{eq:results-lifting}, giving
\begin{align}
 S_{\rm lift}^{(\mathbf{21})}
 &= \pi^2\rho^2\sum_a\operatorname{Tr}\bigl[
    P\mathcal H_a(\mathbf1_6-P)\mathcal H_a
    + P\mathcal H_a P\mathcal H_a\bigr] \notag\\
 &= \pi^2\rho^2\sum_a\operatorname{Tr}(P\mathcal H_a^2)
  = 2\pi^2\rho^2\sum_f\mathrm{d}_f T_{ff}\,.
\end{align}
Since the vevs preserve the diagonal $SU(2)_L$, their squared sum has the form $\sum_a\mathcal H_a^2=\mathrm{d}\otimes\mathbf1_2$, with $\mathrm{d}$ a real symmetric family matrix. In the last equality we chose the family basis where $\mathrm{d}=\operatorname{diag}(\mathrm{d}_1,\mathrm{d}_2,\mathrm{d}_3)$. At fixed family fractions all relative weak rotations thus have equal weight. The cancellation we found for $\mathcal K_{12;12}$ now holds for every pair of distinct families. Together with the family sign rule this leaves only $C_{L;ffhh}$ in this basis.

Could a change of family basis likewise leave only $\mathcal O_{ffhh}$ in our $\mathbf{14}$ benchmark? Viewed as a matrix on the six symmetric family pairs $(fg)$ and $(hk)$, the Wilson coefficient tensor has rank one for uniform weight, since all the $\mathcal O_{ffhh}$ have the same coefficient. With adjoint breaking only the three rows $(ff)$ can be populated, giving rank at most three. In our $\mathbf{14}$ benchmark we find rank six, which no change of family basis can alter.

\subsection{Constraint from proton decay}

What difference does this make for proton decay? In our benchmark the up quarks are already in their mass basis, while the tree-level relation $Y_e=Y_d$ gives the down quarks and charged leptons the same rotation: $Q_f=(u_f,\sum_j V_{fj}d_j)^T$ and $(L_f)_2=\sum_j V_{fj}e_j$.
In the absence of CKM mixing, a charged muon in any $\mathcal O_{ffhh}$ is paired with a charm quark. But breaking with the $\mathbf{14}$ also generates $\mathcal O_{1212}$, which pairs the muon with an up quark. This allows $p\to K^0\mu^+$ even in this limit.
Restoring CKM mixing, for $(u d_j)(u e_k)$ we need $f=h=1$ in Eq.~\eqref{eq:results-operator}, so the family sign rule fixes $g=k$. The ratio of the coefficients of $(us)(u\mu)$ and $(ud)(ue)$ at matching is therefore $\left|\sum_f V_{f2}^2\mathcal I_{1f;1f}/\sum_f V_{f1}^2\mathcal I_{1f;1f}\right|\simeq0.21$.

For EWFU we find $p\to e^+\pi^0$ to be the most constraining channel, for which we evolve $(C_{LL}^e)_{1111}(M)=\sum_f V_{f1}^2 C_{L;1f1f}(M)$ to $\mu_{\rm had}=2$ GeV at leading logarithmic order in QCD \cite{Alonso:2014zka,Jenkins:2017dyc}. Using the lattice central value $|W_{LL}^{p\to\pi^0}|=0.107~\mathrm{GeV}^2$~\cite{Yoo:2021gql}, the Super-Kamiokande partial lifetime limit $2.4\times10^{34}~\mathrm{yr}$~\cite{Super-Kamiokande:2020wjk} gives
\begin{equation}
    |(C_{LL}^{e})_{1111}(2~\mathrm{GeV})|\lesssim 9.2\times10^{-32}~\mathrm{GeV}^{-2}.
\end{equation} 

\begin{figure}[t]
    \centering
    \includegraphics[width=\columnwidth]{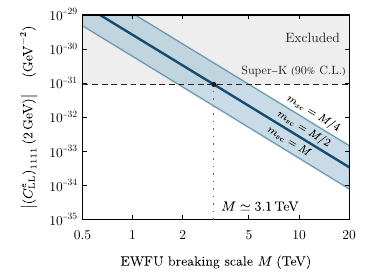}
    \caption{Instanton-induced Wilson coefficient $|(C_{LL}^{e})_{1111}|$ at $\mu=2~\mathrm{GeV}$, including one-loop gauge coupling matching and leading-logarithmic QCD evolution. The blue curve corresponds to $m_{\rm sc}=M/2$, with the band spanning $M/4\leq m_{\rm sc}\leq M$. The gray region is excluded by the Super-Kamiokande limit on $p\to e^+\pi^0$ at 90\% C.L.}
    \label{fig:ewfu-exclusion}
\end{figure}

The running of the weak gauge coupling and the scalar matching correction in Eq.~\eqref{eq:one-loop-matching-gauge-coupling} both enter the instanton exponential. Using the SM beta function $b_2=19/6$ and the embedding index three, we have up to logarithmic corrections
\begin{equation}
    C_{L;fghk}(M)\propto\frac{1}{M^{2+19/18}}\left(\frac{M}{m_{\rm sc}}\right)^{43/18},
\end{equation}
where $m_{\rm sc}=(\bar m_T^8\bar m_H^{35})^{1/43}$. The proton decay constraint on $M$ therefore scales approximately as $(M/m_{\rm sc})^{43/55}$. Figure~\ref{fig:ewfu-exclusion} shows the Wilson coefficient for $m_{\rm sc}=M/2$, for which we obtain $M\gtrsim3.1~\mathrm{TeV}$. To illustrate the sensitivity to the scalar thresholds we plot also a band from $m_{\rm sc} = M/4$ to $m_{\rm sc} = M$.

\section{Conclusion}

We have thus completed the classification of gauge-mediated proton decay in minimal unified theories. Interestingly, the three generations which secure an anomaly-free discrete global symmetry granting proton stability in the Standard Model can, upon unification, either secure its stability by gauge symmetry or precipitate its decay by instantons!

What scales of unification, then, are we probing with searches for proton decay? Although both mechanisms generate dimension-six operators, the present limit on $p\to\pi^0e^+$ probes scales of order $10^{15}$ GeV for perturbative gauge exchange and some twelve orders of magnitude lower for instanton-mediated decay in our one-scale EWFU benchmark. In this benchmark itself, flavor constraints already put proton decay well beyond experimental reach \footnote{For an illustrative example, from the vevs of Eq.~\eqref{eq:letter_vevs} and our up-quark alignment, exchange of the heavy neutral $Sp(6)_L$ gauge bosons at tree-level generates $\mathcal{H}_{\Delta C = 2} = (u^\dagger_L \bar \sigma_\mu c_L)^2/(12 M^2)$. Thus $D$-meson mixing alone probes scales of order a
PeV \cite{HeavyFlavorAveragingGroupHFLAV:2024ctg,Bazavov:2017weg}.}. However, for EWFU with intermediate stages of symmetry breaking between deconstruction and reunification, the different generations can experience different weak gauge couplings, only a combination of which is fixed by the measured weak coupling. Even a modest increase in the coupling controlling proton decay can then compensate, through the instanton exponential, for a much higher scale of flavor violation. It would be interesting to explore the space of EWFU theories more generally and determine the near term flavor signatures of models where proton decay may be imminent.

If proton decay were discovered, could we tell which mechanism was responsible? Perturbative gauge boson exchange generates current-current interactions $(\psi^\dagger\bar\sigma_\mu\psi)^2$, which for $\Delta B=1$ necessarily have mixed chirality $LLRR$. However, instantons can violate precisely this selection rule, and here we have found purely chiral interactions $LLLL$ \footnote{Yukawa interactions can dress the instanton vertex and generate mixed-chirality operators, for example through the sextet $D$ in our benchmark. The qualitative distinction persists so long as the undressed instanton amplitude dominates.}. 

Quite interestingly, Ref.~\cite{Hamaguchi:2024ewe} recently pointed out that this chirality structure can be probed simply by comparing the partial widths into $\eta e^+$ and $\pi^0 e^+$. Super-Kamiokande already sets a 90\% C.L. lower limit of $1.4\times10^{34}\,\mathrm{yr}$ on the partial lifetime for $p\to\eta e^+$~\cite{Super-Kamiokande:2024qbv}. To see why the ratio probes chirality, note that flipping the chirality of the $ud$ pair reverses its axial charge under $T^8$, associated with the octet $\eta$, while the $u$ and $d$ charges under $T^3$, associated with the $\pi^0$, cancel for either chirality~\cite{Claudson:1981gh,Kaymakcalan:1983uc}. For either chirality structure alone, the Wilson coefficients cancel in the ratio, leaving only phase space and hadronic matrix elements. Using Eq.~(4.3) of \cite{Hamaguchi:2024ewe} with central hadronic estimates for the gauge-mediated mechanisms in Table~\ref{tab:decayComparison} gives \footnote{We quote the central lattice estimates as in Ref.~\cite{Hamaguchi:2024ewe}, Sec.~4.1. As discussed therein, the small mixed-chirality matrix element for the $\eta$ has a substantial relative uncertainty, and the lattice calculation neglects disconnected contractions \cite{Aoki:2017puj}. For comparison, the leading-order chiral expressions (Secs.~3.3 and 4.1) imply ratios of $0.0045$ and $0.38$, respectively.}
\begin{equation}
    \frac{\Gamma(p\to\eta e^+)}{\Gamma(p\to\pi^0e^+)}
    \simeq\begin{cases}
        0.0013 & SU(5),\,\mathrm{Spin}(10),\\
        0.51 & \mathrm{EWFU}.
    \end{cases}
\end{equation}
Thus among minimal unified theories, if the leading gauge contributions dominate, discovery of proton decay into both modes at comparable rates would point specifically to electroweak-flavor unification.

\begin{acknowledgments}
PS would like to thank Alex Pomarol for insightful discussions.
The work of SK and AM is partially supported by the National Science Foundation under grant PHY2412701. PS acknowledges financial support from the Spanish Ministry of Science and Innovation (MICINN) through the Spanish State Research Agency, under Severo Ochoa Centres of Excellence Programme 2025-2029 (CEX2024-001441-S). This work is also part of the R\&D\&i project PID2023-146686NB-C31, funded by MICIU/AEI/10.13039/501100011033/ and by ERDF/EU. GPT-6.2 Astra was used to help identify the benchmark presented in the appendix, to perform technical cross-checks, and to edit the manuscript.

\end{acknowledgments}

\appendix

\section{Model details}
\label{app:model-details}

In Ref.~\cite{Davighi:2022fer} the quark hierarchies arose from ratios of breaking scales. Here we want a one-scale benchmark to cleanly constrain the scale at which EWFU could appear using proton stability. We use the fact that the unified Higgs fields contain weak doublets for every pair of fermion families. The scalar potential determines which linear combination remains light, and hence how much of the unified Yukawa each pair inherits. 
We give an example of how to obtain the observed quark masses and mixings with  renormalized couplings set at $M$, and work throughout at tree level and to lowest order in $v_{\rm EW}/M$ unless otherwise indicated. 

\subsection{Breaking to the Standard Model}

Consider a quark of fixed color. In the ordering $(u_1,d_1,u_2,d_2,u_3,d_3)^T$ a weak rotation is $\mathbf 1_3\otimes R$, since it mixes $u_i$ and $d_i$ in the same way for each family $i$. A rotation acting on family alone takes the form $V_f\otimes\mathbf 1_2$. Preserving $\mathbb J_L=\mathbf 1_3\otimes i\sigma_2$ requires $V_f^T V_f=\mathbf 1_3$, so the unitary $V_f$ is real and these transformations form an $O(3)$ subgroup of $Sp(6)_L$.

To obtain the vevs breaking $Sp(6)_L\times Sp(6)_R$ to $SU(2)_L\times SU(2)_R$ as in the main text, we can square quadratic identities among the $S_a$. For example $\{S_1,S_2\}=-S_2$ suggests adding $\|\{\Phi_s^1,\Phi_s^2\}+M\Phi_s^2\|^2$ for $s=L,R$. Likewise use $\{S_1,S_3\}=S_3$, $S_3^2-S_2^2=S_1$ and $\sum_a S_a^2=2\mathbf 1$. We normalize the $\mathbf{14}$ kinetic terms as $(1/4)\text{tr}(D_\mu\Phi_s^a)^2$.

Now, collect the four $Sp(6)_R$ fundamentals $\chi_A$ as columns of a $6\times 4$ matrix $\chi$. Take
\begin{align}
 V\supset{}&(\operatorname{tr}\chi^\dagger\chi-M^2)^2
 +\|(\Phi_R^1-M)\chi\|^2\nonumber\\
 &+(\operatorname{tr}\chi^\dagger\chi)^2
 -\operatorname{tr}[(\chi^\dagger\chi)^2],
 \label{eq:chi-potential}
\end{align}
with unspecified positive coefficients. If $x_A$ are the eigenvalues of $\chi^\dagger\chi$, the last line is just $2\sum_{A<B}x_A x_B$. Since $x_A\geq0$, this and the first term vanish together precisely when one eigenvalue is $M^2$ and the rest vanish. 
The term involving $\Phi_R^1$ fixes the third family direction. Since $SU(4)_C\times SU(2)_R$ is still unbroken by the $\Phi$ vevs, we are free to place the $\chi$ vev in the fourth color-lepton component and the lower right-handed weak component, with $SU(3)_C\times U(1)_Y$ unbroken with $Y=T_R^3+Q_{B-L}/2$.

\subsection{Quark masses from the light Higgs}

For each pair of families $i,j$ the Higgs field $H_r$ contains a $(2,2)$ of $SU(2)_L\times SU(2)_R$. Its two columns are weak doublets $H^u_{r,ij}$ and $H^d_{r,ij}$ of hypercharge $+1/2$ and $-1/2$, respectively. There are nine family pairs and two complex fields $H_r$, giving 36 weak doublets in all. In left-handed Weyl notation the quark terms in $y_r\Psi_L H_r\Psi_R^c$ are
\begin{equation}
 y_r Q_i u_j^c H^u_{r,ij}+y_r Q_i d_j^c H^d_{r,ij},
 \label{eq:quarkvertex}
\end{equation}
with one Yukawa $y_r$ per copy for all nine pairs. We set the independent Yukawas to the conjugate Higgs fields to zero at $M$ and return to this choice below.

Below $M$ we want only the SM Higgs $h$. Writing $\widetilde H^d=i\sigma_2(H^d)^*$ we can diagonalize the squared masses in the basis $(H_r^u,\widetilde H_r^d)$ where all doublets have hypercharge $+1/2$. We tune one squared mass to zero to lowest order in $v_{\rm EW}/M$. Let $W_r$ give the overlaps of $H_r^d$ with $\widetilde h$. Since $\widetilde{\widetilde h}=-h$ we have
\begin{align}
 H^u_{r,ij}&=U_{r,ij}h+\cdots,
 & Y_u&=\sum_r y_r U_r,\nonumber\\
 \widetilde H^d_{r,ij}&=-W_{r,ij}^*h+\cdots,
 & Y_d&=\sum_r y_r W_r .
 \label{eq:overlaps}
\end{align}
The dots denote heavy fields. The entries of $U_r$ and $-W_r^*$ together give the normalized light eigenvector. 

It may be interesting to note that even one complex $H$ suffices to fit the quark masses and CKM matrix. The advantage of taking two is that we can first work out the up hierarchy using just $H_1^u$, and then mix in $\widetilde H_2^d$ to produce the down hierarchies and CKM without changing any of the up Yukawa ratios.

We will control the profile of the light Higgs using quartic couplings to the EWFU-breaking scalars, which become mass terms upon inserting the vevs. Suppose we included only couplings to two $\Phi_L$'s or two $\Phi_R$'s. These give mass matrices acting on the rows or columns respectively of $H_1^u$, which we can diagonalize independently, giving a rank one up Yukawa.
The mixed quartics of Eq.~\eqref{eq:benchmark_lagrangian} allow us to change both family indices together, giving\begin{equation}
 V\supset M^2\kappa_1^{ab}\sum_{ij}
 (H^u_{1,ij})^\dagger(S_a H_1^u S_b)_{ij}.
 \label{eq:mixed}
\end{equation}
Here acting on the right family index amounts to multiplying on the right by $S_b^T=S_b$. We turn on $\kappa_1^{22}=-\epsilon_{12}$ and $\kappa_1^{33}=-\epsilon_{23}$. The first mixes $H^u_{1,11}$ with $H^u_{1,22}$ since $S_2$ exchanges families 1 and 2 in both indices. Likewise the second mixes $H^u_{1,22}$ with $H^u_{1,33}$.

We take diagonal mass terms
\begin{equation}
 V\supset\delta M^2\|H_1\|^2+
 \frac{1-\delta}{2}\sum_{s=L,R}\|\Phi_s^2 H_1\|^2 .
 \label{eq:rowmass}
\end{equation}
Here $\Phi_s^2$ is the second breaking field of $Sp(6)_s$. Since $S_2^2=\operatorname{diag}(1,1,0)$, the $\Phi_L^2$ term adds $(1-\delta)M^2/2$ to the squared masses in the first two rows, leaving the whole third row untouched. We include $\Phi_R^2$ to do the same for the columns, leaving only the $33$ entry with its bare mass. Thus $(H^u_{1,11},H^u_{1,22},H^u_{1,33})$ have squared-mass matrix
\begin{equation}
 M^2\begin{pmatrix}
 1&-\epsilon_{12}&0\\
 -\epsilon_{12}&1&-\epsilon_{23}\\
 0&-\epsilon_{23}&\delta
 \end{pmatrix}.
 \label{eq:chain}
\end{equation}

With $\epsilon_{12}=\epsilon_{23}=\delta=0$ only $H^u_{1,33}$ is light in this array and only the top gets a Yukawa from it. The other eight doublets have squared masses at least $M^2/2$ and remain heavy for small mixings.

To find how much of $h$ now appears in $H^u_{1,11}$ and $H^u_{1,22}$ we solve their zero-momentum equations of motion projected onto $h$, i.e. the first two rows of Eq.~\eqref{eq:chain} acting on the light eigenvector,
\begin{equation}
 U_{1,11}=\epsilon_{12}U_{1,22},\qquad
 U_{1,22}=\frac{\epsilon_{23}}{1-\epsilon_{12}^2}U_{1,33}.
\end{equation}
None of the mass terms mixes diagonal with off-diagonal doublets, so the latter have zero overlap with $h$. The charm quark gets a Yukawa through one mixing with the third family. For the up quark we have to pass through charm as well. Mixing with the heavy doublets lowers the light squared mass. To compensate, the last row fixes $\delta$. Taking positive mixings we have
\begin{equation}
 \frac{y_u}{y_c}=\epsilon_{12},\qquad
 \frac{y_c}{y_t}=\frac{\epsilon_{23}}{1-\epsilon_{12}^2},\qquad
 \delta=\frac{\epsilon_{23}^2}{1-\epsilon_{12}^2}.
\end{equation}

\subsection{One light doublet for both quark sectors}

We have fixed $U_1$ up to normalization. Since it is diagonal with three nonzero entries, we can obtain any down profile by taking linear combinations of its rows. Let us therefore arrange $W_2^*=L U_1$ with $L$ acting on the left-handed family index. By Eq.~\eqref{eq:overlaps} this amounts to requiring $\widetilde H_2^d=-L H_1^u$ along the light direction. We can accomplish this simply by adding to the potential at the breaking vacuum
\begin{equation}
 \rho_H M^2\|\widetilde H_2^d+L H_1^u\|^2,\qquad \rho_H>0 .
 \label{eq:common}
\end{equation}
For any $H_1^u$ we can minimize over $\widetilde H_2^d$ to make the square vanish, leaving precisely the up potential above. The down component does contribute to the kinetic term of $h$, so normalizing $h$ rescales all three up overlaps together.

Take $y_1=y_2=y$ real, and write $\widehat y_u,\widehat y_d$ for the diagonal quark Yukawas. Since the up quarks are already in their mass basis, we want $d_i=V_{ij}d_j^{\rm mass}$ with $V$ the CKM matrix. Taking the right-handed rotations trivial, this substitution in Eq.~\eqref{eq:quarkvertex} requires $V^T Y_d=\widehat y_d$. Thus we need $L\widehat y_u=V\widehat y_d$, or
\begin{equation}
 L=V\operatorname{diag}\!\left(
 \frac{y_d}{y_u},\frac{y_s}{y_c},\frac{y_b}{y_t}\right).
 \label{eq:L}
\end{equation}
Thus for example the doublets coupling to $Q_1 b^c$ and $Q_2 b^c$ acquire light components even though those coupling to $Q_1 t^c$ and $Q_2 t^c$ have none. Normalizing the common light doublet gives
\begin{gather}
 H_1^u=\frac{\widehat y_u}{y}h+\cdots,\qquad
 \widetilde H_2^d=-\frac{V\widehat y_d}{y}h+\cdots,\nonumber\\
 y^2=\operatorname{tr}(\widehat y_u^2+\widehat y_d^2).
 \label{eq:normalized}
\end{gather}
This gives $Y_u=\widehat y_u$ and $Y_d=V^*\widehat y_d$ in Eq.~\eqref{eq:overlaps}, including the CKM phase.

How do we get Eq.~\eqref{eq:common} from the unified potential? Consider
\begin{align}
 V\supset{}&\rho_H M^2\|H_2\|^2+
 \rho_H\sum_a d_a\|\Phi_L^a H_1\|^2\nonumber\\
 &+\big[\rho_H\,c_{ab}H_2^T(\mathbb J_L\otimes\mathbb J_R)
 \Phi_L^a\Phi_L^b H_1+\mathrm{h.c.}\big].
 \label{eq:hol}
\end{align}
Interestingly the nine ordered products of the three vevs span all family matrices. Explicitly
\begin{equation}
 c_{ab}S_a S_b=
 \begin{pmatrix}
 c_{11}+c_{22}&-c_{12}&c_{23}\\
 -c_{21}&c_{22}+c_{33}&c_{31}\\
 c_{32}&c_{13}&c_{11}+c_{33}
 \end{pmatrix}.
 \label{eq:products}
\end{equation}
Thus we can simply choose the complex quartics $c_{ab}$ to give $L$. Likewise since $L^\dagger L$ is diagonal by unitarity of $V$, we can choose the three real $d_a$ to give $\sum_a d_a S_a^2=L^\dagger L$.

To see the cross term in Eq.~\eqref{eq:hol}, suppress the family indices for a moment and write each bidoublet as $H_r=(H_r^u,H_r^d)$, with rows carrying the left weak index and columns the right. Thus $\mathbb J_L$ contracts the row indices with $i\sigma_2$ and $\mathbb J_R$ does just the same for the columns. Expanding the column contraction gives
\begin{equation*}
 (H_2^u)^T i\sigma_2 H_1^d-(H_2^d)^T i\sigma_2 H_1^u .
\end{equation*}
Restoring the family indices and inserting the vevs, the latter term gives
\begin{align}
 &-\rho_H M^2\sum_{ij}(H^d_{2,ij})^T i\sigma_2 (L H_1^u)_{ij}\nonumber\\
 &\qquad=\rho_H M^2\sum_{ij}(\widetilde H^d_{2,ij})^\dagger (L H_1^u)_{ij},
\end{align}
which together with its conjugate completes the square.

What about the other 18 doublets? So far the masses preserve $SU(2)_R$, so interchanging the up and down columns gives a second light solution in $H_1^d$ and $H_2^u$. In particular the large overlap on $H^u_{1,33}$ is repeated on $H^d_{1,33}$. Giving a mass just to the latter would suffice to lift it.

The $\chi$ vev picks out precisely the third down column. Using $\mathbb J_R$ we can likewise pick out the third up column. Contracting the right index of each Higgs, take
\begin{align}
 V&\supset\sum_A\left(\|\chi_A^\dagger H_1\|^2
 +\|\chi_A^T\mathbb J_R H_2\|^2\right)\nonumber\\
 &\longrightarrow M^2\sum_i\left(
 \|H^d_{1,i3}\|^2+\|H^u_{2,i3}\|^2\right).
\end{align}
These terms lift the second solution and vanish on the first. Being positive they cannot introduce another zero mode, so we have just one light Higgs with $U_2=W_1=0$. Even for $\epsilon_{12}=\epsilon_{23}=\delta=0$ at fixed $L,\rho$ the other 35 doublets remain massive. A small negative shift of the tuned squared mass and a positive quartic along the light direction give electroweak breaking.

For example, the running SM parameters at $10$ TeV~\cite{Antusch:2025fpm} give $y\simeq0.79$, $\epsilon_{12}\simeq0.0020$, $\epsilon_{23}\simeq0.0036$ and $\delta\simeq1.3\times10^{-5}$.
Higher-order matching and corrections of order $v_{\rm EW}/M$ will in general require readjusting the couplings, particularly for the smaller Yukawas.

\subsection{Splitting the leptons from the down quarks}

Since both unified Higgs fields are $SU(4)_C$ singlets, whatever the light profile we have $Y_e^{(0)}=Y_d^{(0)}$ for the tree-level Yukawas. Likewise the Dirac neutrino Yukawa obeys $Y_\nu^{(0)}=Y_u^{(0)}$. We do not address neutrino masses here, as in Ref.~\cite{Davighi:2022fer}.

How can we communicate the breaking by $\chi$ to the Yukawas? Consider the complex sextet $D^{AB}=-D^{BA}$ with
\begin{align}
 \mathcal L&\supset\tfrac12\lambda_L D^\dagger\Psi_L\Psi_L
 +\tfrac12\lambda_R D\Psi_R^c\Psi_R^c
 +\mathrm{h.c.},\nonumber\\
 V&\supset m_D^2\sum_{A<B}|D^{AB}|^2+\eta_D\|\chi D\|^2 .
\end{align}
The symplectic contraction at each sextet vertex pairs opposite weak components of the same family. Contracting $\chi$ with one index of $D$ shifts the squared mass of the leptoquarks $D^{a4}$ to $M_{q\ell}^2=m_D^2+\eta_D M^2$, leaving the diquarks $D^{ab}$ at $M_{qq}^2=m_D^2$. Though the $6$ is real we take $D$ complex so we can give it two units of matter number $X$. This forbids $\epsilon_{ABCD}D^{AB}D^{CD}$, which would mix a diquark with a conjugate leptoquark and allow perturbative proton decay. The vevs preserve $B=(X+Q_{B-L})/4$.

\begin{figure}[htbp]
\centering
\begin{tikzpicture}[x=1.06cm,y=1.04cm]
 \path (0,0.48);
 \draw (-2.55,0)--(-1.12,0)--(0,-1.18)--(1.12,0)--(2.55,0);
 \draw[dashed] (-1.12,0)--(1.12,0);
 \draw[dashed] (0,-1.18)--(0,-1.95);
 \fill (-1.12,0) circle (1.5pt) (1.12,0) circle (1.5pt)
       (0,-1.18) circle (1.5pt);
 \node[above] at (-2.03,0) {$d_i,e_i$};
 \node[above] at (2.03,0) {$d_j^c,e_j^c$};
 \node[above] at (0,0) {$D$};
 \node[above] at (-1.12,0) {$\lambda_L$};
 \node[above] at (1.12,0) {$\lambda_R$};
 \node[left] at (-.58,-.63) {$u_i,\nu_i$};
 \node[right] at (.58,-.63) {$u_j^c,\nu_j^c$};
 \node[right] at (0,-1.75) {$h^{0*}$};
\end{tikzpicture}
\par\medskip
{\small
\setlength{\tabcolsep}{4pt}
\begin{tabular}{@{}ccccc@{}}
External & Internal & Sextet & Yukawa & Multiplicity\\
\hline
\noalign{\vskip 2pt}
$d,d^c$ & $u,u^c$ & $D_{qq}$ & $(Y_u^{(0)})_{ij}^*$ & 2\\[3pt]
$d,d^c$ & $\nu,\nu^c$ & $D_{q\ell}$ & $(Y_\nu^{(0)})_{ij}^*$ & 1\\[3pt]
$e,e^c$ & $u,u^c$ & $D_{q\ell}$ & $(Y_u^{(0)})_{ij}^*$ & 3
\end{tabular}}
\caption{Sextet correction to the down-quark and charged-lepton Yukawas. For a red external quark the antisymmetry of $D$ leaves just green and blue internal quarks.}
\label{fig:sextet}
\end{figure}

At one-loop this leads to a splitting of the down quark and charged lepton Yukawas by the diagram in Fig.~\ref{fig:sextet}.
Since $Y_\nu^{(0)}=Y_u^{(0)}$, we see that subtracting the down correction from the charged-lepton correction leaves twice the difference of the leptoquark and diquark loop functions, giving just a log of the squared mass ratio when we neglect internal fermion masses. Thus in the unified basis we estimate
\begin{equation}
 Y_e-Y_d\supset\kappa Y_u^{(0)*},\qquad
 |\kappa|\sim\frac{2|\lambda_L\lambda_R|}{16\pi^2}
 \left|\log\frac{M_{qq}^2}{M_{q\ell}^2}\right|.
 \label{eq:split}
\end{equation}
Above $M$ the same diagram renormalizes the Yukawas to the conjugate Higgses $(\mathbb J_L\otimes\mathbb J_R)H_r^*$ proportionally to $\lambda_L\lambda_R y_r^*$. Setting this coupling to zero at $M$ was only a boundary condition to simplify the analysis.

Adjusting the common tree Yukawa to reproduce $y_b$ we have $y_\tau\simeq|y_b+\kappa y_t|$ neglecting mixing and taking positive $y_b,y_t$. We can choose the phase of $\lambda_L\lambda_R$ to lower $y_\tau$. Interestingly the fractional correction is enhanced by $y_t/y_b$ (cf.~Ref.~\cite{Volkas:1995yn}). At $10$ TeV we need $(y_b-y_\tau)/y_t\simeq0.0029$, while for example $M_{q\ell}/M_{qq}=2$ and $|\lambda_L|=|\lambda_R|=0.40$ give $|\kappa|\sim0.0028$.

But then for the second family the same $|\kappa|$ gives $|\kappa|y_c\sim8\times10^{-6}$ well below $y_\mu-y_s\simeq3.6\times10^{-4}$. However, which charged leptons couple to the top in Fig.~\ref{fig:sextet} depends on our choice of Higgs profile. For arbitrary unitary matrices $Q,R$ we would obtain the same quark masses and CKM matrix if we had arranged
\begin{equation}
 Y_u=Q\widehat y_u,\qquad
 Y_d=Q V^*\widehat y_d R^\dagger .
 \label{eq:quarkrotations}
\end{equation}
The common left-handed rotation $Q$ drops out of the CKM matrix and the right-handed down rotation $R$ never enters it. To diagonalize the down Yukawa we form $V^T Q^\dagger Y_d R=\widehat y_d$. Applying the same rotations to the charged leptons gives
\begin{equation}
 V^T Q^\dagger Y_e R\simeq\widehat y_d+
 \kappa V^T Q^\dagger Q^*\widehat y_u R .
 \label{eq:leptonrotations}
\end{equation}
The left-hand side is the charged-lepton Yukawa matrix in the down-quark mass basis. Its singular values give the charged-lepton Yukawas. We can use $Y_u$ for $Y_u^{(0)}$ to this order. Since the loop involves the conjugate up Yukawa, the common rotation enters as $Q^\dagger Q^*$ and need not cancel. Thus also the $22$ entry can receive an appreciable contribution $\kappa y_t(V^T Q^\dagger Q^*)_{23}R_{32}$ from the top. We leave a full matching calculation and lepton fit with more general profiles to future work. 

\bibliography{refs}
\nocite{Davighi:2022bqf,
        Cordova:2024ypu,
        Delgado:2024pcv,
        Choi:2026oqz,
        HeavyFlavorAveragingGroupHFLAV:2024ctg,
        Bazavov:2017weg,
        Aoki:2017puj}

\end{document}